\documentclass[12pt]{spieman}  % 12pt font required by SPIE;
\usepackage{amsmath,amsfonts,amssymb}
\usepackage{graphicx}
\usepackage{setspace}
\usepackage{tocloft}
\title{Toward 100-TW, Sub-100-as X-ray Pulses at SHINE: ESASE-Enabled Multistage Fresh-Slice Amplification
}

\author{Zhiqiang Rao}
\author[2]{Nanshun Huang}
\author[2]{Duan Gu}
\author[2*]{Guanglei Wang}
\author[2*]{Haixiao Deng}

\affil[1]{Shanghai Institute of Applied Physics, Chinese Academy of Sciences, Shanghai, 201210, China.}
\affil[2]{Shanghai Advanced Research Institute,Chinese Academy of Sciences, Shanghai, 201210, China.}
\affil[*]{Address correspondence to: wangguanglei@sari.ac.cn}
\affil[*]{Address correspondence to: denghx@sari.ac.cn}

\cftpagenumbersoff{figure}
\cftpagenumbersoff{table} 
\begin{document} 
\maketitle

\begin{abstract}
X-ray free electron lasers (XFELs) with increasing peak power continue to advance ultrafast science, nonlinear X-ray interactions, and strong-field structural dynamics. Extending coherent X-ray sources into the hundred terawatt attosecond regime would provide a new class of probes combining atomic-scale wavelengths, attosecond durations, and near-relativistic X-ray field strengths under tight focusing. We present an integrated design study for the FEL-I beamline of SHINE, based on its electron beam parameters and available undulator configuration. The design combines enhanced self-amplified spontaneous emission (ESASE), transverse beam tilt, optical klystron enhancement, multistage fresh-slice amplification, and undulator tapering. ESASE produces a train of narrow current spikes on an attosecond timescale, while the transverse beam tilt selects one spike for isolated lasing and suppresses amplification from neighboring spikes outside the undulator good-field region. The resulting X-ray pulse is successively amplified by fresh electron slices in downstream undulator sections, enabling efficient energy extraction beyond conventional XFEL saturation. Start-to-end simulations predict isolated X-ray pulses with peak powers exceeding 100 TW and durations below 100 as within a realistic undulator length. These results provide numerical evidence for the feasibility of hundred-terawatt attosecond operation in the modeled SHINE FEL-I configuration and identify the matching conditions required for its implementation.
\end{abstract}

% Include a list of up to six keywords after the abstract

\begin{spacing}{2}   % use double spacing for rest of manuscript

\section{Introduction}

Linear accelerator based X-ray free electron lasers (XFELs) are the leading sources of fully coherent X-ray radiation, delivering ultrashort pulses with unprecedented peak brightness and power. XFEL radiation is produced when a high brightness GeV electron beam travels through a long undulator beamline. Modern XFEL facilities routinely generate pulses with durations from several femtoseconds to tens of femtoseconds and peak powers from the gigawatt to terawatt level, corresponding to pulse energies of up to several millijoules \cite{Bos16,FLASH,LCLS,SACLA,FERMI,PAL,EXFEL,SwissFEL,sxfel,schneidmiller2026generation}. These capabilities have transformed the study of matter at atomic length and ultrafast time scales, enabling major advances in molecular dynamics, single particle imaging, femtosecond crystallography, and high energy density science  \cite{SPI,Neutze2000,Seibert2011,ma2026toward}.

The continuous increase in XFEL peak power over the past decade, from the gigawatt to the terawatt regime \cite{ParisTW,JiaweiTW}, has opened access to previously unexplored regimes of light matter interaction. Combining multi-keV photon energies, femtosecond to attosecond pulse durations, and extreme peak intensities, XFELs provide a unique platform for investigating fundamental phenomena at the interface of atomic, plasma, and quantum physics. Examples include nonlinear quantum electrodynamics (QED) processes such as vacuum polarization and photon–photon scattering \cite{Lamb,Nafe}, relativistic plasma dynamics relevant to advanced particle acceleration \cite{Blumenfeld,Gonsalves}, and searches for physics beyond the Standard Model, including axion-mediated dark-matter interactions \cite{Covi,Wilczek}. Extending XFEL peak powers into the petawatt regime represents the next major milestone in the development of coherent X-ray sources. At such power levels, tightly focused XFEL pulses could potentially reach intensities approaching $(10^{26} W/cm^2)$, corresponding to electromagnetic fields near the Schwinger limit and enabling access to strong-field QED phenomena \cite{Mourou}. Such capabilities would provide an unprecedented opportunity to explore vacuum nonlinearities and other quantum-field effects under extreme conditions.

In high gain XFELs, the radiation power saturates when the electron beam experiences significant energy loss and phase slippage within the ponderomotive potential \cite{Slip}. The saturation power is determined by the properties of the driving electron beam, including its emittance, energy spread, and peak current \cite{Pel16,xu2026highpower}, as well as by the undulator configuration and the FEL operating mode. Considerable progress has been achieved through the development of high brightness photo injectors, advanced bunch compression techniques, external laser based schemes such as enhanced self-amplified spontaneous emission (ESASE), and post-saturation undulator tapering\cite{yan2026attoshine,Zho05,orzechowski1986,PhysRevAccelBeams.19.020705}. These approaches have enabled XFEL peak powers approaching the terawatt level. Nevertheless, a fundamental challenge remains, achieving substantially higher peak currents while preserving the low emittance and small energy spread required for efficient FEL amplification. Collective effects during compression, including coherent synchrotron radiation, longitudinal space charge, wakefields, and microbunching instabilities, impose stringent and often competing constraints on beam quality.

Here we propose a integrated scheme for generating hundred-Terawatt X-ray FEL pulses by combining enhanced self-amplified spontaneous emission with multistage fresh-slice amplification (MSA) \cite{Pra15,PhysRevLett.120.264801,PhysRevLett.132.035002,prat2026widely}. The key feature of the scheme is its ability to increase the local beam current to tens of kiloamperes through laser based beam manipulation, thereby circumventing the compression limits imposed by collective effect induced beam degradation. In addition, the multistage fresh-slice technique exploits previously unused temporal slices of the electron bunch to sequentially amplify the X-ray pulse in successive undulator sections, extending the effective energy extraction well beyond the conventional saturation limit. This combination supports ultrahigh peak power, attosecond pulse durations, and flexible photon energy tuning within the fixed hardware constraints of SHINE FEL-I. 

Start-to-end simulations using realistic machine parameters provide numerical evidence that hundred-terawatt attosecond pulses can be generated in this configuration. The predicted performance is achieved within the SHINE FEL-I undulator line through the synergistic integration of ESASE current enhancement, transverse tilt slice selection, optical klystron assisted amplification, undulator tapering, and multistage fresh-slice power extraction. These results establish a realistic pathway toward ultrahigh power attosecond XFELs and open new opportunities for strong field and ultrafast science with coherent X-ray radiation. Throughout this work, the demonstrated performance is described as hundred-terawatt operation, petawatt-class operation is regarded only as a possible future extension requiring further optimization and validation.

This paper presents the first design study of a hundred-terawatt attosecond XFEL based on the proposed ESASE enabled multistage fresh-slice amplification scheme. The Scheme and principle section introduces the underlying physical concept and outlines the key modifications required for implementation. The Electron beam dynamics section presents start-to-end beam dynamics simulations and analyzes the formation and transport of the high current ESASE enhanced beam. The FEL performance section demonstrates, through full FEL simulations, the generation of hundred-terawatt attosecond X-ray pulses. Finally, the Conclusion summarizes the main results and discusses future prospects.

\section{Scheme and principle}

Figure 1 illustrates the proposed scheme implemented at FEL-I, the hard X-ray beamline of the Shanghai High Repetition Rate XFEL and Extreme Light Facility (SHINE)\cite{Zhao:2024rig}. Covering a photon-energy range of 3–15 keV, FEL-I is designed to operate with 8.0 GeV electron beams and is scheduled to begin user operation in 2027. SHINE is a next generation X-ray free electron laser facility based on continuous wave superconducting radio frequency (CW-SCRF) technology, delivering 100 pC electron bunches with root mean square (rms) durations of 15–30 fs at repetition rates of up to 1.0 MHz. The FEL-I beamline has been specifically optimized for advanced operating modes, including high power ultrashort pulse generation, high brightness SASE operation, mode locked FEL emission, two-color operation, and hard X-ray self-seeding\cite{Pra15,Lut16,Tan13,Pra15a,Tho08}, making it a natural platform for the implementation of the present scheme.

The FEL-I undulator system comprises 42 variable gap planar undulator modules with a period length of 26 mm and an active length of 4 m per module. Adjacent modules are separated by compact magnetic chicanes that provide independently adjustable temporal delays of up to 5.0 fs and transverse beam offsets of several hundred micrometers. These chicanes play a central role in fresh-slice amplification, optical klystron assisted gain, and transverse
overlap control. The inter-module sections additionally host quadrupole magnets, orbit correctors, and beam position monitors for precise trajectory control. Two longer chicanes installed near the center of the beamline support two-color operation and hard X-ray self-seeding. Downstream of the undulator line, an X-band transverse deflecting structure (TDS) enables sub-femtosecond diagnostics of the electron beam, while a gas detector provides shot-to-shot measurements of the FEL pulse energy \cite{Liu04032025,PhysRevAccelBeams.22.090701,HuangMing}.

\begin{figure}[h]
    \centering
    \includegraphics[width=1\textwidth]{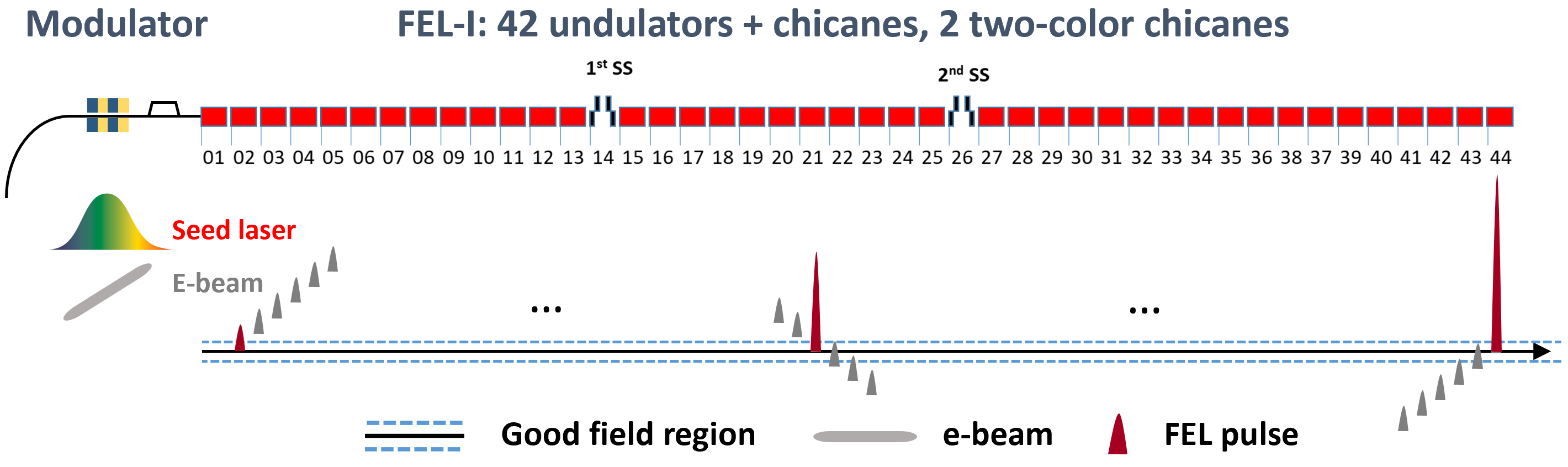}
    \caption{Top: schematic layout of the FEL-I beamline of SHINE. The undulator beamline consists of 42 undulator modules interleaved with magnetic chicanes, and an ESASE modulator with a period length of 20 cm. Two larger chicanes in the middle of the beamline support two-color and self-seeding operation. Bottom: operating principle of the proposed scheme. A transversely tilted electron beam is modulated by an external laser to generate an attosecond current spike train. One selected spike drives the initial FEL pulse, which is subsequently amplified by fresh slices in downstream undulator sections.}
    \label{fig:1}
\end{figure}

The lower panel of Figure 1 schematically illustrates the operating principle. Before entering the undulator line, the electron beam is transversely tilted using a dispersion based streaking technique \cite{Guetg2018b}. Residual dispersion is intentionally introduced in the FEL-I switchyard by adjusting a quadrupole magnet located in a dispersive position. In combination with the residual energy chirp generated during bunch compression, this produces a nearly linear correlation between the longitudinal and transverse coordinates of the beam. In the present study, an initial energy chirp of approximately 1.0 \% and a residual dispersion of about -0.26 m are used, yielding a transverse beam tilt corresponding to an rms beam size of roughly 2.0 mm in the undulator. This approach relies exclusively on standard accelerator components, is straightforward to implement, and has previously been demonstrated experimentally at both LCLS and SwissFEL for the generation of high power and ultrashort FEL pulses.

The tilted electron beam subsequently co-propagates with a long wavelength laser pulse in the ESASE modulator, where a periodic
energy modulation is imprinted onto the longitudinal phase space. After passing through a magnetic chicane with optimized longitudinal
dispersion, the energy modulation is converted into density modulation, producing a train of ultrashort current spikes with peak currents
exceeding 10 kA. This ESASE technique enables the generation of shorter FEL pulses with reduced gain lengths, demonstrating distinct capabilities for ultrafast X-ray free electron lasers. In the present design, a 400 nm seed laser is chosen to balance available laser pulse energy, current spike duration, and the requirement for isolated lasing. This wavelength also provides a convenient temporal spacing between neighboring ESASE
spikes, allowing the transverse tilt and the undulator good field region to select a single spike. The laser spot size is chosen to be approximately three times the transverse rms size of the electron beam mentioned above to ensure full transverse overlap and nearly uniform energy modulation across the bunch, while also improving coupling to the fundamental FEL mode and suppressing higher order transverse modes.

Following ESASE manipulation, the selected trailing current spike is aligned to the undulator axis using standard orbit correction techniques and serves as the active lasing slice in the first amplification stage. The remaining current spikes are intentionally displaced outside the undulator good field region and therefore do not contribute to FEL amplification. This transverse phase space selection is essential for obtaining an isolated pulse rather than an ESASE driven pulse train.  To reduce the undulator length required to reach saturation, the optical klystron effect \cite{Bon92,Pra21} is employed in the first stage through optimization of the longitudinal dispersion in the first several chicanes. This reduces the saturation length by approximately 25\%, leaving additional undulator modules available for subsequent amplification. This is achieved by optimizing the longitudinal dispersion of the first three to four chicanes, corresponding to delay values of approximately 1.0 fs or less per chicane.

The radiation pulse generated in the first stage is then successively amplified using fresh electron slices in the downstream undulator sections. At the beginning of each stage, the radiation is re-overlapped with an unspoiled current spike both temporally and transversely. Temporal synchronization is achieved through the inter module chicanes, while transverse alignment is controlled using the beam offsets generated by the chicanes together with local orbit correctors. Finally, undulator tapering is applied after saturation to maximize energy extraction from the electron beam, and the taper profiles of the subsequent amplification stages are further optimized to maximize the final pulse energy.

\section{Simulation results of Beam Dynamics and FEL Performance}

The SHINE accelerator was optimized to evaluate the proposed high power XFEL scheme through start-to-end simulations. Beam dynamics in the injector were modeled using ASTRA \cite{ASTRA} with one million macroparticles, while the downstream linac and transport beamlines were simulated using ELEGANT \cite{Borland2000}. Collective effects, including longitudinal space charge (LSC), coherent synchrotron radiation (CSR), and wakefields, were fully included throughout the simulations. The SHINE superconducting accelerator consists of five accelerating sections (L1, LH, L2, L3, and L4), three bunch compressors (BC1, BC2 and BC3), and a downstream dechirper section. The LH section contains a 3.9 GHz third harmonic cavity for longitudinal phase space linearization, whereas the other accelerating structures operate at 1.3 GHz. Following the second compression stage, the beam is accelerated to the 8 GeV class in L3 and L4, both operated on crest to preserve the optimized longitudinal phase space. The phases of L1, LH, and L2 were adjusted to generate the energy chirp required for the beam tilt scheme.

Figure 2(a) shows the longitudinal phase space at the exit of the linac. The electron beam carries a charge of 100 pC and has a FWHM duration of approximately 60 fs. Although coherent synchrotron radiation introduces slight distortions at the bunch head and tail, the beam core remains well preserved. The optimized accelerator configuration preserves a nearly linear energy chirp in the central portion of the electron bunch, thereby providing the longitudinal phase space correlation required for beam tilt operation. The central region exhibits a peak current of approximately 2.0 kA, a normalized emittance of 0.2 $\mu$m$\cdot$rad, and a slice energy spread of about 1.0 MeV. The final beam energy is 8.01 GeV with an rms linear energy chirp of approximately 0.7 \%.

The energy chirped beam is subsequently transported through the SHINE switchyard, where selected quadrupole magnets are adjusted to introduce a controlled residual dispersion of approximately -0.26 m. Owing to the nearly linear longitudinal phase space, the combination of energy chirp and transverse dispersion generates a clean transverse beam tilt, as illustrated in Figure 2(b). The effective transverse width of the good-field region (GFR) of the FEL-I undulator is approximately \(50~\mu\mathrm{m}\). For the simulated beam tilt, this width maps onto a longitudinal selection window shorter than the \(400~\mathrm{nm}\) separation between adjacent ESASE current spikes, allowing only one current spike to remain within the GFR and contribute to FEL amplification.

\begin{figure}[h]
    \centering
    \includegraphics[width=1\textwidth]{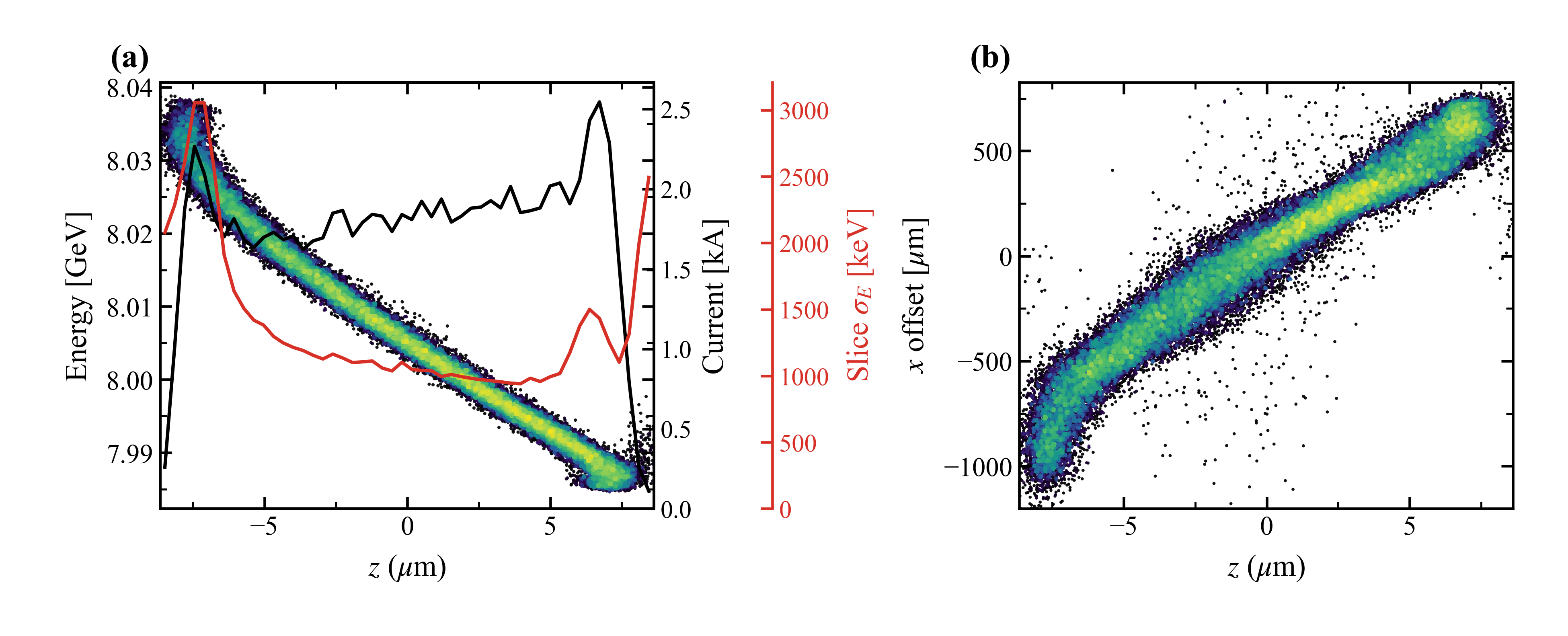}
    \caption{Electron beam longitudinal phase space at the linac exit and the resulting transverse beam tilt distribution after transport through the switchyard with a residual dispersion of -0.26 m. }
    \label{fig:1}
\end{figure}

The tilted beam is transported to the ESASE section. The modulator consists of eight effective periods of 0.2 m each and operates at a maximum undulator parameter of K=36. An 400 nm Ti:sapphire laser is employed to balance the available pulse energy with the requirements of multistage fresh-slice amplification. The laser pulse duration is chosen to be 500 fs (FWHM), ensuring nearly uniform modulation across the useful portion of the electron bunch.

Figure 3(a) shows the optimized peak current as a function of the normalized modulation amplitude A. Peak currents exceeding 10 kA can be achieved for modulation amplitudes around $A\approx6$, sufficient to initiate strong superradiant emission. Considering the tradeoff between achievable peak current and laser induced energy spread, a modulation amplitude of A=6.7 is selected, corresponding to a seed laser pulse energy of approximately 4.5 mJ. The resulting longitudinal phase space and current profile show a pronounced local current enhancement, producing a train of ultrashort current spikes with a representative peak current of approximately 12 kA. The laser induced energy modulation reaches about six times the intrinsic slice energy spread, yielding current spikes with characteristic durations on the order of 100 as.

\begin{figure}[h]
    \centering
    \includegraphics[width=1\textwidth]{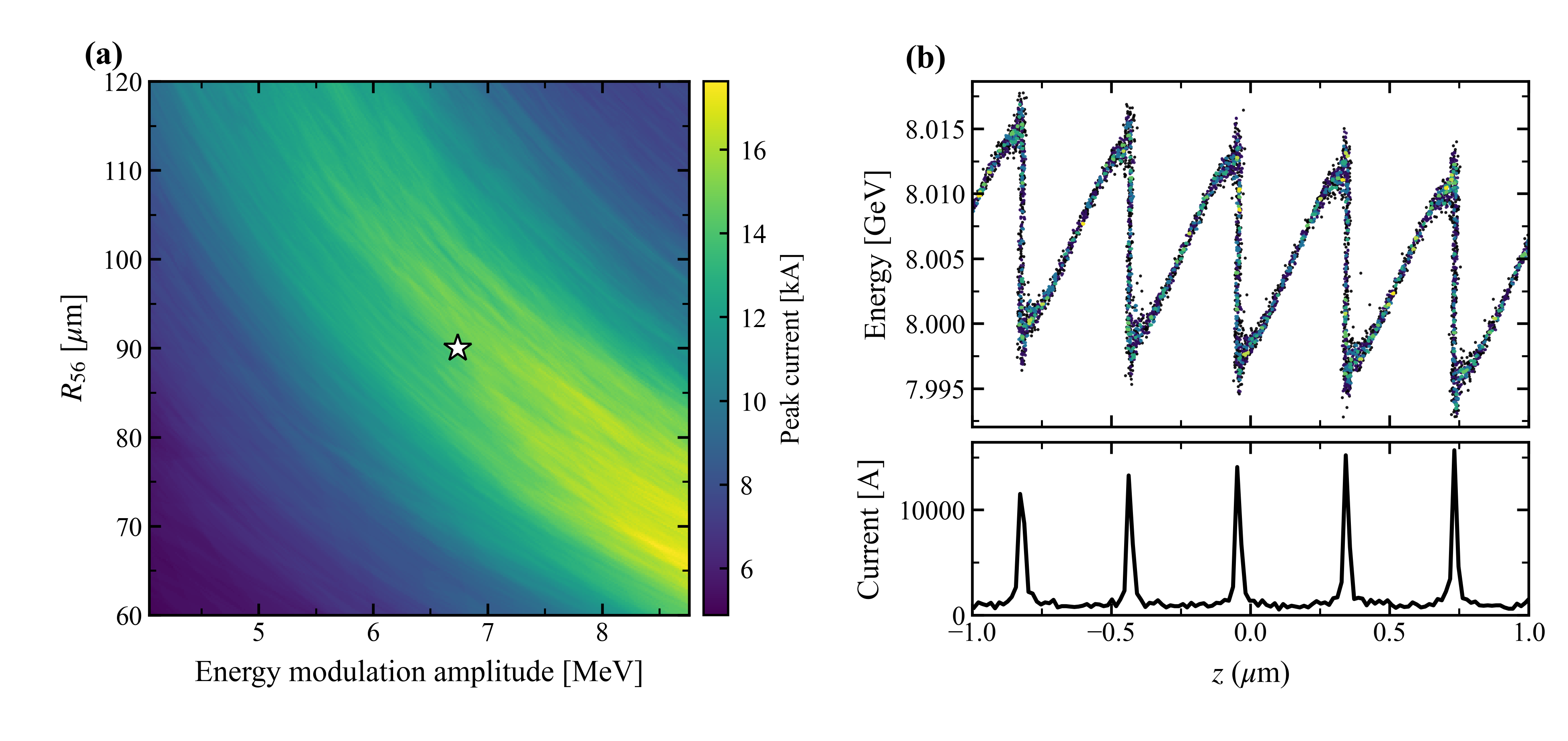}
    \caption{ESASE modulation scan, current spike train, and longitudinal phase space after modulation. ESASE current spike generation. The optimized modulation produces attosecond current spikes with peak currents in the 10 kA range. A modulation amplitude near A=6.7 balances current enhancement against laser induced energy spread.}
    \label{fig:1}
\end{figure}

The ESASE enhanced beam distribution obtained from ELEGANT was imported into GENESIS for three dimensional time dependent FEL simulations \cite{Gen}. The lengths of the individual amplification stages and the undulator taper profiles were optimized to maximize the final output power while preserving temporal isolation. The first stage consists of five undulator modules and amplifies the selected ESASE current spike from shot noise to the gigawatt level, thereby providing a sufficiently strong and temporally localized radiation seed for the downstream stages. The subsequent amplification stages are operated with shorter undulator sections, typically one module per stage, so that each fresh slice contributes to coherent energy extraction before significant slice degradation or satellite pulse growth occurs. A moderate undulator taper is applied along the cascade to compensate for the large beam energy chirp and the radiation induced energy loss, thereby maintaining the local resonance condition and improving the FEL extraction efficiency. With the optimized taper profile, the final pulse energy is increased by approximately \(50\%\) compared with the untapered case.

Within the first 25 m of the undulator, the radiation power grows from shot noise and reaches approximately 3.76 GW at a photon energy of 3.0 keV. After the fifth undulator module, a magnetic chicane introduces a temporal delay of 1.2 fs together with a transverse offset of $-44.8~\mu$m, enabling spatiotemporal overlap between the radiation pulse and a fresh current spike in the subsequent stage. The radiation is thereby amplified to approximately 25.16 GW. Repetition of this process throughout the undulator line allows successive fresh slices of the electron beam to contribute to amplification. As a result, the radiation pulse continues to grow far beyond the conventional saturation limit while simultaneously shortening through superradiant emission \cite{Bonifacio19901,Bonifacio1991}.

Figure 4 summarizes the FEL performance. After amplification through 38 stages, an isolated attosecond pulse is obtained with a peak power of 121 TW and a duration of 37 as (FWHM). The radiation evolution shows that the scheme is not a simple stage by stage addition of independently generated FEL pulses. Instead, a single temporally localized wave packet, produced by the selected ESASE current spike, is successively delayed and overlapped with fresh high current electron slices. The radiation phase is therefore preserved across the stages, allowing each fresh slice to contribute coherently to energy extraction. This behavior is consistent with superradiant FEL amplification, in which the pulse shortens while its peak power continues to grow beyond the conventional saturation regime. As shown in Figure 4, the peak power increases approximately as \(P\propto z^2\), while the pulse duration decreases with propagation distance, following the expected scaling of \(\tau\propto z^{-1/2}\) for superradiant emission \cite{PhysRevLett.98.034802}. The simultaneous power growth and pulse shortening therefore show that the high output power is produced by coherent superradiant amplification of a single attosecond wave packet through successive fresh electron slices. The combination of ESASE current enhancement, fresh-slice amplication, inter stage spatiotemporal matching, and undulator tapering enables efficient energy extraction and supports the generation of hundred-Terawatt attosecond XFEL pulses.

The weak satellite in XFEL temporal profile of Figure 4(b) is mainly caused by the finite longitudinal extent and residual internal structure of the selected current spike. During the multistage fresh-slice amplification process, different portions of the same selected spike can overlap with the radiation field at slightly different stages and experience different gain histories. In addition, the slippage effect, limited good field region, and imperfect spatiotemporal overlap lead to a small amount of residual amplification at the edges of the selected slice. As a result, weak satellite features appear around the dominant attosecond pulse. Their growth remains strongly suppressed because both the transverse overlap and the local resonance condition are optimized for the central part of the target spike.

\begin{figure}[h]
    \centering
    \includegraphics[width=1\textwidth]{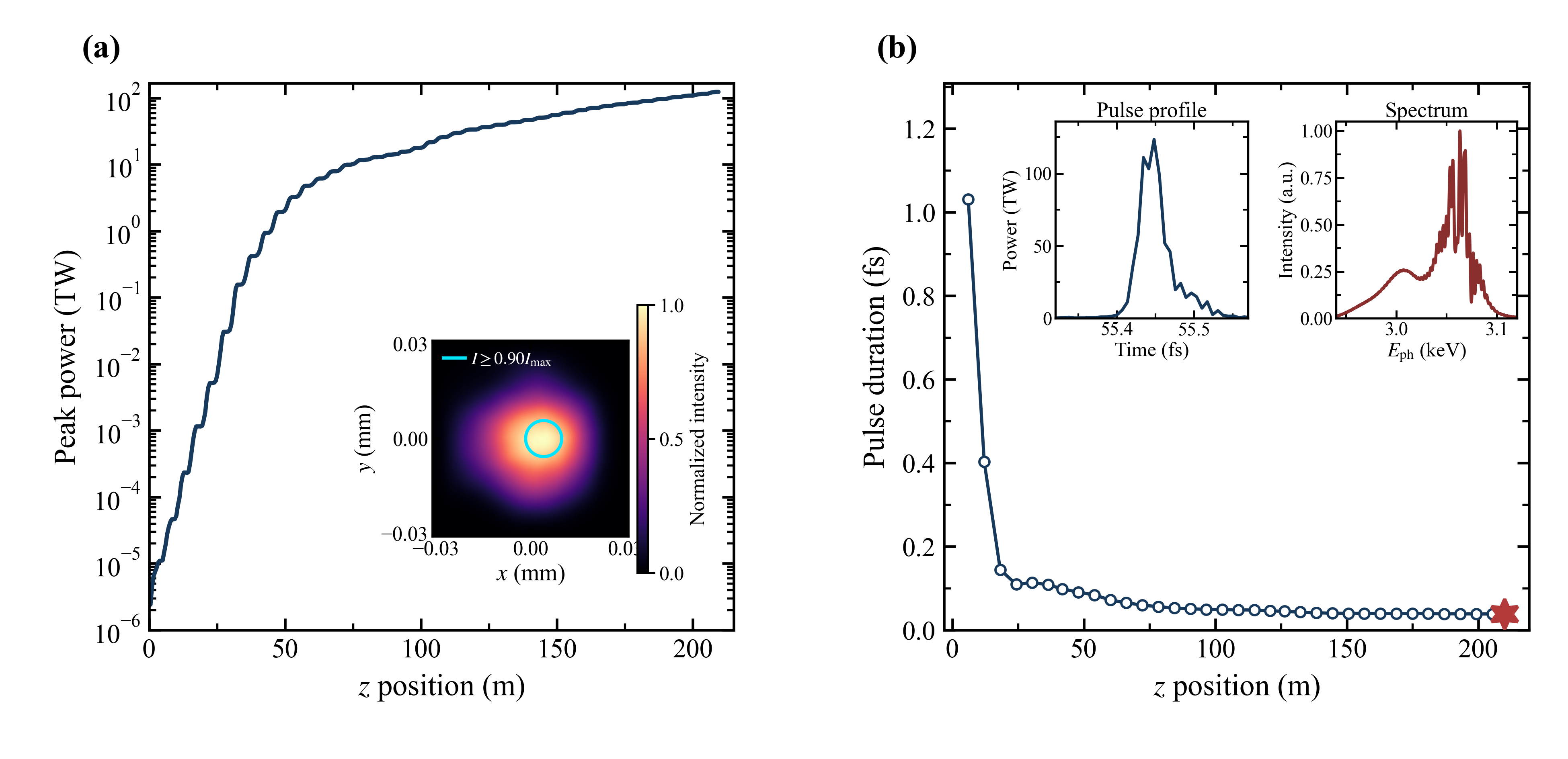}
    \caption{FEL amplification and final radiation properties. (a) Evolution of the peak power along the undulator line. (b) Evolution of the pulse duration along the amplification line. The simultaneous power growth and pulse shortening indicate superradiant FEL amplification. The insets show the final XFEL transverse intensity distribution, temporal power profile, and spectrum.}
    \label{fig:1}
\end{figure}

\section{RF Jitter Tolerance and FEL Output Stability}

RF amplitude and phase fluctuations are among the principal sources of electron beam instability in XFEL facilities and can directly affect the radiation output. To assess the robustness of the proposed attosecond XFEL scheme, realistic RF errors were therefore included in the start-to-end beam dynamics simulations. The rms phase jitter was set to 0.01 deg for the L1, L2, L3 and L4 sections and 0.02 deg for the third harmonic linearizer. The rms amplitude jitter was assumed to be 0.01\% for all accelerating sections. A total of 100 statistically independent machine realizations were generated by randomly sampling these errors around the nominal working point. The resulting electron beam energy jitter was approximately 0.007\%, comparable to the experimentally measured value of 0.01\%.

For each realization, the electron beam was tracked with ELEGANT from the injector to the entrance of the FEL-I undulator line. For the present scheme, the sensitivity to RF jitter is determined primarily by the linear energy chirp required for transverse slice selection. Phase and amplitude fluctuations in LINAC perturb the mean beam energy, energy chirp, and slice energy spread at the linac exit. During transport through the switchyard, the energy variation is converted into a transverse displacement according to \(x(\zeta) \simeq \eta_x \delta(\zeta)\). Consequently, fluctuations in the energy chirp modify the beam tilt and the longitudinal interval contained within the undulator good-field region. After ESASE modulation, these variations affect the peak current, duration, and slice energy spread of the selected current spike, whereas fluctuations in the mean beam energy introduce an additional detuning from the nominal undulator setting. They therefore influence both the radiation seed generated in the first undulator stage and its subsequent overlap with fresh electron slices. The RF jitter analysis was accordingly performed by correlating the beam energy, chirp, transverse tilt, and selected spike parameters with the final XFEL pulse energy, peak power, duration, and temporal profile.

For each realization, the electron beam was tracked with ELEGANT from the injector exit to the FEL-I undulator entrance. RF fluctuations introduce variations in the beam energy and linear energy chirp, which modify the dispersion induced beam tilt and the longitudinal region selected by the undulator good-field region. The resulting changes in the selected ESASE current spike and the undulator detuning affect both the radiation seed generated in the first stage and its subsequent overlap with fresh electron slices. These effects were evaluated through their influence on the final XFEL peak power, pulse duration, and temporal profile.

The resulting electron distributions were subsequently imported into GENESIS for FEL simulations. The undulator configuration, chicane delays, transverse orbit settings, and taper profile were kept identical to those of the nominal case. To separate the influence of accelerator fluctuations from the statistical variation associated with SASE startup, the same initial shot noise realization was used for all perturbed electron distributions. An independent shot noise ensemble should be evaluated separately to determine the total expected output fluctuation.

\begin{figure}[h]
    \centering
    \includegraphics[width=1\textwidth]{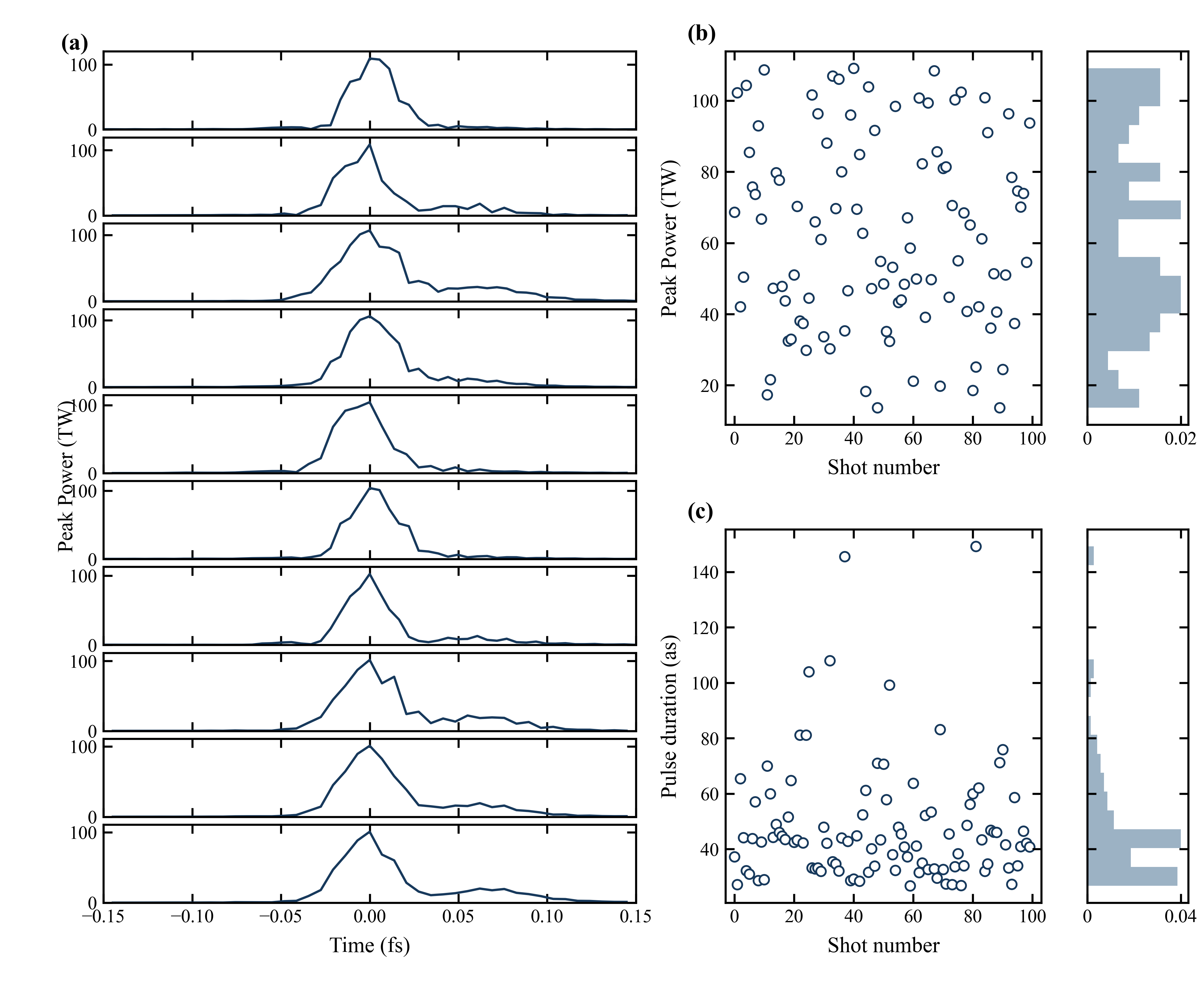}
    \caption{FEL output stability under RF amplitude and phase fluctuations. (a) Temporal power profiles of ten selected shots with peak powers exceeding 100 TW. (b) Peak power and (c) FWHM pulse duration for 100 statistically independent machine realizations. The histograms on the right show the corresponding probability density distributions.}
    \label{fig:1}
\end{figure}

The output stability was characterized in terms of the X-ray peak power, pulse duration, spectrum, and temporal contrast in Figure 5. For the 100 simulated realizations, the mean peak power and its rms fluctuation are $62.47\pm26.97$ TW, the corresponding pulse duration is $47.81\pm21.82$ as,and approximately 13\% of the pulses exceed a peak power of 100 TW. The 10 selected XFEL temporal profiles obtained from all jitter realizations are presented in a single panel on a common laboratory time axis. This representation retains both the arrival time variation and changes in the pulse shape, thereby showing the combined fluctuations in pulse duration, peak power, and satellite intensity. Most realizations preserve a single dominant attosecond pulse. The observed profile variations arise mainly from fluctuations in the selected ESASE current spike and changes in the spatiotemporal overlap between the radiation pulse and successive fresh electron slices.

Realizations with lower output pulse energies are primarily associated with RF induced beam energy fluctuations. RF phase and amplitude errors modify the mean beam energy, energy chirp, with accompanying changes in the slice energy spread. In the dispersive switchyard, the slice centroid position follows \(x(\zeta) \simeq \eta_x \delta(\zeta)\). Mean energy fluctuations shift the beam orbit, while changes in the chirp alter the transverse tilt and hence the position and extent of the electron slices within the undulator good-field region. These perturbations can reduce the gain in the first undulator section, weakening the radiation seed for downstream amplification. With the orbit corrections and interstage delays held fixed, they can also degrade the overlap between the radiation pulse and successive fresh slices. Variations in the seed power and slice matching consequently affect the amplification of the same radiation pulse throughout the undulator line, leading to fluctuations in the final pulse energy and duration.

The statistical results show that the proposed scheme remains effective in the presence of realistic RF fluctuations, provided that the energy chirp, transverse slice selection, and fresh-slice overlap remain close to their optimized values. RF amplitude and phase errors are expected to constitute the dominant accelerator related contribution because they directly perturb the longitudinal phase space and the dispersion induced beam tilt. Other machine perturbations, including magnet power supply errors, chicane delay errors, and transverse orbit jitter, are not included in the present analysis. Within their anticipated operational tolerances, these effects are expected to be smaller than the RF induced variations and should not change the main conclusion. FEL shot noise represents an additional intrinsic source of fluctuation rather than an accelerator error and will be evaluated separately in a complete stability assessment.

\section{Conclusion}

To conclude, we have proposed a scheme for generating hundred-terawatt attosecond X-ray pulses at the FEL-I beamline through coherent integration of ESASE and MSA methodologies, providing a feasible route for X-ray performance breakthroughs. We emphasize that our implementation combines operational simplicity with high efficiency, enhancing local electron beam current and utilizing essentially the entire electron bunch in the ultra short X-ray pulse generation. Simulation results show that at a photon energy of 3.0 keV, it is possible to produce pulses with an average FWHM duration of approximately 37 as and peak power of 121 TW in the SHINE FEL-I beamline. These results provide numerical evidence for the feasibility of hundred-terawatt, sub-100-as operation within the modeled SHINE FEL-I hardware constraints. 
This unprecedented high power will push the peak intensity of coherent X-ray beams to relativistic levels. The wavelength tunability of XFELs also motivates extending the scheme to other photon energies and exploring the conditions required for petawatt-class attosecond output in the soft and hard X-ray regimes. Further developments could include chirped pulse amplification, adapted from established techniques in intense near-infrared laser systems, and integration with X-ray free electron laser oscillators. Although these extensions require further investigation, they offer possible routes toward higher X-ray intensities. Such advances could enable coherent X-ray beams with relativistic field strengths, opening new opportunities to investigate particle acceleration, QED vacuum phenomena, dark matter production mechanisms, and vacuum birefringence.

\section*{Acknowledgments}

The authors gratefully acknowledge all collaborators involved in this research. All calculations were performed at the Shanghai
Advanced Research Institute, Chinese Academy of Sciences. 
This work was supported by the National Natural Science Foundation of China (12125508, 12575162), the National Key Research and Development Program of China (2024YFA1612104, 2024YFA1612201), the International Cooperation Program,Shanghai Municipal Commission of Science and Technology (26140780400).

\subsection*{Competing interests}

The authors declare that there is no conflict of interest regarding the publication of this article.

\subsection*{Data, Materials, and Code Availability}
The data that support the findings of this study are not publicly available at this time but may be
obtained from the authors upon reasonable request

%%%%% References %%%%%

\bibliography{report}   % bibliography data in report.bib
\bibliographystyle{spiejour}   % makes bibtex use spiejour.bst

\listoffigures
\listoftables

\end{spacing}
\end{document}